\documentclass[twocolumn]{aastex63}
\usepackage{multirow}
\usepackage[figuresright]{rotating}
\usepackage{subfigure}
\usepackage{epic,eepic}
\usepackage{graphicx}
\usepackage{longtable}
\usepackage{float}
\usepackage{lineno}
\usepackage{pifont}
\usepackage{gensymb}
\usepackage{multirow}
\usepackage{amsmath}
\usepackage{color}

\shorttitle{}
\shortauthors{Zhao et al.}

\begin{document}

\title{Unveiling Compact Objects with Radial Velocity and Astrometry: I. A Sample from 35 Million Radial Velocities and the {\it Gaia} DR4 Non-Single Star Catalog}

\correspondingauthor{Song Wang}
\email{songw@bao.ac.cn}

\author[0009-0005-5459-7433]{Xinlin Zhao}
\affiliation{Department of Physics and Chongqing Key Laboratory for Strongly Coupled Physics, Chongqing University, Chongqing, 401331, China}

\author[0000-0003-3116-5038]{Song Wang}
\affiliation{National Astronomical Observatories, Chinese Academy of Sciences, Beijing 100101, China}
\affiliation{Institute for Frontiers in Astronomy and Astrophysics, Beijing Normal University, Beijing 102206, China}

\author{Buhui Lv}
\affiliation{National Astronomical Observatories, Chinese Academy of Sciences, Beijing 100101, China}
\affiliation{School of Astronomy and Space Science, University of Chinese Academy of Sciences, Beijing 100049, China}

\author{Xihong Luo}
\affiliation{Department of Physics and Chongqing Key Laboratory for Strongly Coupled Physics, Chongqing University, Chongqing, 401331, China}

\author[0000-0002-2419-9590]{Xiaohong Yang}
\affiliation{Department of Physics and Chongqing Key Laboratory for Strongly Coupled Physics, Chongqing University, Chongqing, 401331, China}

\author[0000-0002-2874-2706]{Jifeng Liu}
\affiliation{National Astronomical Observatories, Chinese Academy of Sciences, Beijing 100101, China}
\affiliation{School of Astronomy and Space Science, University of Chinese Academy of Sciences, Beijing 100049, China}
\affiliation{New Cornerstone Science Laboratory, National Astronomical Observatories, Chinese Academy of Sciences, Beijing 100101, China}

\begin{abstract}

A number of dormant compact objects in detached binaries have been discovered through radial velocity and astrometry, enabling the construction of a more complete mass distribution function for them. Recently, {\it Gaia} DR4 released a non-single-star two-body orbit catalog containing more than 0.6 million single-lined binaries, offering an unprecedented sample for uncovering compact objects in binaries.
By combining its orbital solutions with multi-epoch radial velocities from several large spectroscopic surveys, we identified 719 binaries with reliable Keplerian solutions and mass functions above $0.1\,M_{\odot}$. 
We further selected systems with a minimum mass of companion greater than $1\,M_{\odot}$ and a mass ratio below unity, yielding 33 newly identified high-confidence compact object candidates.
Among them, two candidates have minimum masses exceeding $2\,M_{\odot}$, placing them in the regime of supermassive neutron stars or mass-gap black holes, while five candidates have minimum masses between $1.8\,M_{\odot}$ and $2\,M_{\odot}$, suggesting they likely host massive or supermassive neutron stars.
This sample greatly increases the number of dormant compact object candidates and provides valuable targets for follow-up analysis (e.g., spectral disentangling) to confirm their nature.

\end{abstract}


\section{Introduction}

A complete mass distribution function of compact objects offers a pathway to understanding stellar evolution and the mechanisms of supernova explosions. 
Over the past decade, radial velocity (RV) monitoring and astrometry have been widely employed to search for compact objects in binaries. 
Compared with traditional X-ray observations, these two methods can detect compact objects residing in detached binaries that lack X-ray emission, which constitute the majority of compact binaries. 
Both approaches have already contributed significantly to rapidly expanding the sample of known compact objects, opening up the possibility of constructing a more accurate mass distribution function. 
For instance, a number of neutron star (NS) \citep{2022ApJ...940..165Y,2022NatAs...6.1203Y,2024OJAp....7E..58E,2024OJAp....7E..27E,doi:10.1126/sciadv.aeg3307} and black hole (BH) candidates \citep{2014Natur.505..378C,2022NatAs...6.1085S,2022A&A...664A.159M,2023MNRAS.518.1057E,2023MNRAS.521.4323E,2024A&A...686L...2G,2024NatAs...8.1583W}  have been discovered through RV monitoring and astrometry. 
More remarkably, 126 BH binaries, including 26 robust detections and 100 candidates, have been identified using {\it Gaia} DR4 data \citep{refId0}. 
Consequently, with the release of {\it Gaia} Data Release 4 (DR4) astrometric and spectroscopic data, the sample of compact objects is expected to grow substantially.

In {\it Gaia} DR3, the {\it $nss\_two\_body\_orbit$} (NTBO) table, based on the non-single-star (NSS) model \citep{2023A&A...674A...1G}, provides a large sample of single-lined binaries with Keplerian orbital solutions. 
The NTBO table in {\it Gaia} DR3 has therefore been widely used to search for compact objects \citep{2023MNRAS.518.1057E,2023MNRAS.521.4323E,2024A&A...686L...2G,2024NatAs...8.1583W,2024OJAp....7E..58E,2024OJAp....7E..27E,doi:10.1126/sciadv.aeg3307}.
In {\it Gaia} DR4, the NTBO table provides orbital parameters, such as the orbital period, eccentricity, and RV semi-amplitude, for approximately 5.9 million binaries. 
Among these binaries, 356,545 systems are classified as "SB1" and 253,233 as "AstroSpectroSB1", both of which are considered likely to host a compact object. 
For example, the 126 newly discovered black hole binaries \citep{refId0} were identified using the astrometric and spectroscopic data in the NTBO table of {\it Gaia} DR4. 
As a result, the NTBO table in {\it Gaia} DR4 serves as a valuable database for searching for high-confidence compact objects.

In this work, we carried out a systematic search for compact objects with the aim of constructing a sample of compact binaries. 
We first selected systems classified as "SB1" or "AstroSpectroSB1" from the NTBO table of {\it Gaia} DR4. 
We then used spectroscopic data from multiple surveys to obtain RV measurements for these systems. 
Through RV fitting, we finally identified 719 systems with mass functions greater than $0.1 M_{\odot}$.
The paper is organized as follows.
In Section \ref{sec:obs_data}, we detailed the spectroscopic observations.
In Section \ref{sec:method}, we estimated the gravitational masses of the visible stars in our sample and performed Keplerian orbital fits.
In Section \ref{sec:discussion}, we constructed a high-confidence sample of compact object candidates.
Finally, we present a summary in Section \ref{sec:summary}.

\section{Spectroscopic observations} 
\label{sec:obs_data}

We constructed our sample from the NTBO table of {\it Gaia} DR4, selecting 356,545 "SB1" binaries and 253,233 "AstroSpectroSB1" binaries. 
To derive accurate Keplerian orbital solutions, we obtained RV measurements for these systems by cross-matching them against spectroscopic data from several large spectroscopic surveys.

We combined a large RV catalog comprising about 35 million RV measurements, based on observations by the Large Sky Area Multi-Object Fiber Spectroscopic Telescope \citep[LAMOST;][]{2015RAA....15.1095L}, the Galactic Archaeology with HERMES \citep[GALAH;][]{2012ASPC..458..421Z}, the Dark Energy Spectroscopic Instrument \citep[DESI;][]{2019AJ....157..168D}, the Radial Velocity Experiment \citep[RAVE;][]{2020AJ....160...82S}, and the Sloan Digital Sky Survey (SDSS), including the Baryon Oscillation Spectroscopic Survey \citep[BOSS;][]{2013AJ....146...32S}, the Sloan Extension for Galactic Understanding and Exploration \citep[SEGUE;][]{2009AJ....137.4377Y}, and the Apache Point Observatory Galactic Evolution Experiment \citep[APOGEE;][]{2019PASP..131e5001W}.

LAMOST performs optical spectroscopic surveys at both low-resolution ($R\sim1800$) and medium-resolution ($R\sim7500$).
The low-resolution spectra (LRS) cover a broad wavelength range from 3690 \AA\ to 9100 \AA\ \citep{2015RAA....15.1095L}. 
In contrast, the medium-resolution spectra (MRS) are recorded in two separate arms, covering 4950--5350 \AA\ (blue) and 6300--6800 \AA\ (red), respectively \citep{2020arXiv200507210L,2021RAA....21..292W}.
With approximately 13 million LRS and 17 million MRS spectra released in DR13, LAMOST has become one of the most productive spectroscopic databases for large-scale studies.

GALAH is a large observing program based on the High Efficiency and Resolution Multi-Element Spectrograph mounted on the Anglo-Australian Telescope \citep{2012ASPC..458..421Z}. 
Up to 400 stars can be observed simultaneously at high spectral resolution ($R\sim28000$). 
Its fourth data release contains 1,085,520 spectra of 917,588 Galactic stars \citep{2025PASA...42...51B}, offering an invaluable resource for detailed Galactic archaeology.

DESI conducts a spectroscopic survey aimed at probing the nature of dark energy and the large-scale structure of the universe \citep{2019AJ....157..168D}.
Mounted on the Mayall 4-meter telescope at Kitt Peak National Observatory, DESI records spectra over 3600--9800 \AA, with the spectral resolution varying from $R\sim5500$ across the wavelength range.

RAVE is a spectroscopic survey of stars in the southern sky, conducted with the Six Degree Field multi-object spectrograph on the 1.2-meter UK Schmidt Telescope at the Anglo-Australian Observatory \citep{2006AJ....132.1645S}. 
Its medium-resolution spectra ($R\sim7500$) concentrate on the calcium triplet region covering 8410--8795 \AA. 
The sixth data release (DR6) comprises 518,387 spectra of 451,783 unique stars \citep{2020AJ....160...82S}, providing a large set of RVs that complements the northern-sky surveys described above.

Combining multi-epoch, multi-wavelength imaging with spectroscopic observations, 
SDSS has been conducted with two facilities: the 2.5-meter Sloan Foundation Telescope at Apache Point Observatory and the 2.5-meter du Pont Telescope at Las Campanas Observatory. 
In the optical regime, targets are observed through two complementary programs, namely 
BOSS \citep{2013AJ....146...32S}, which covers 3700--9800 \AA, and SEGUE \citep{2009AJ....137.4377Y}, spanning 3850--9200 \AA. 
In the near-infrared, APOGEE \citep{2019PASP..131e5001W} provides spectroscopic coverage from 15000 \AA\ to 17000 \AA.


\section{Method}
\label{sec:method}

\subsection{Distance and extinction}

\begin{figure}
    \center
    \includegraphics[width=0.48\textwidth]{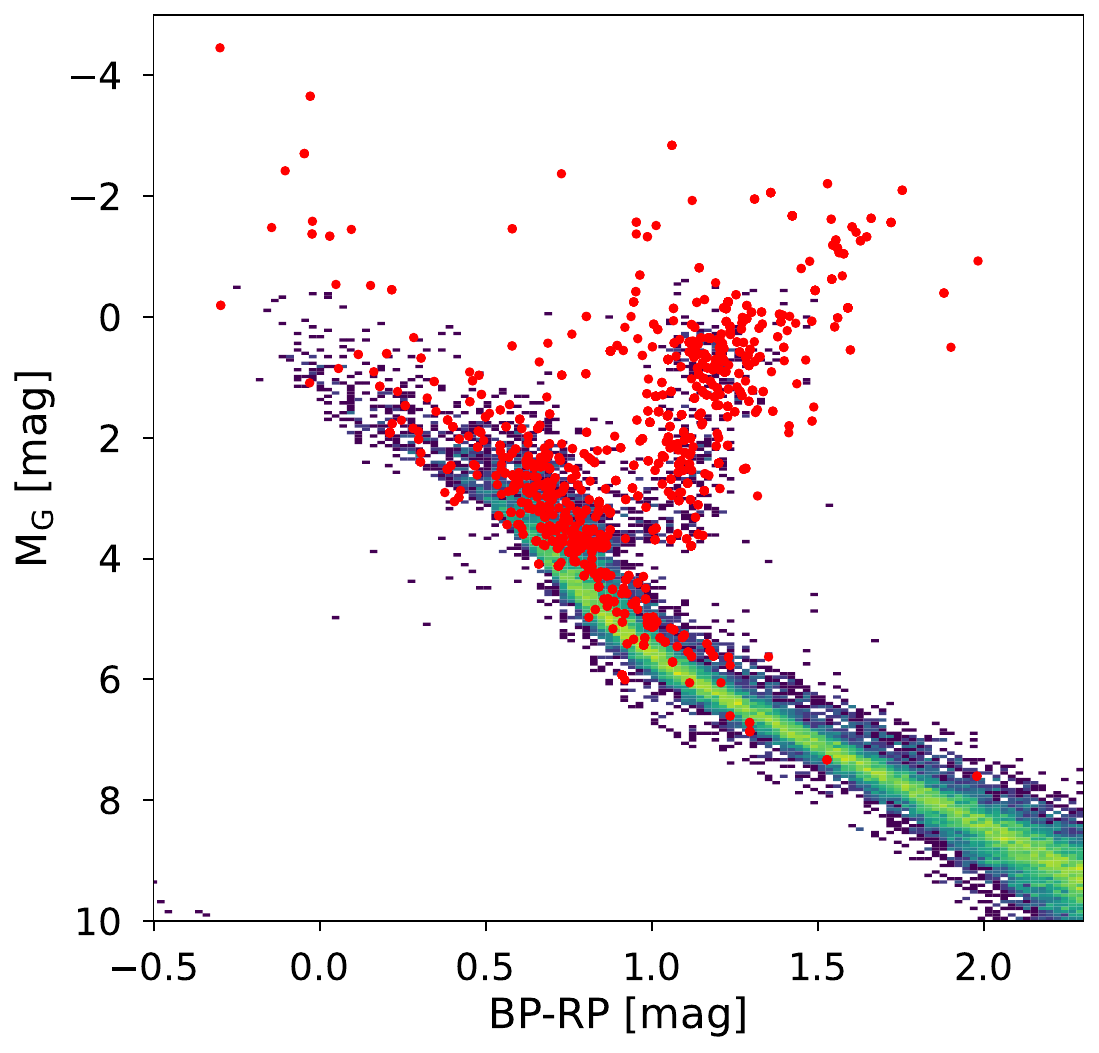}
    \caption{Positions of the 719 systems in our sample with well-determined Keplerian orbital solutions in the HR diagram. For comparison, background stars from {\it Gaia} EDR3 are overplotted, selected with distances $d <$ 100 pc, magnitudes $4<G_{\rm mag}<16$, and Galactic latitudes $|b|$ $>$ 40 deg. White dwarf--main-sequence binaries were removed following the region cuts of \cite{2021MNRAS.506.5201R}.} 
    \label{hrd.fig}
\end{figure}

In this work, we adopted the distance estimates derived from {\it Gaia} DR3 \citep{2021AJ....161..147B}.
Using these distances, we estimated the reddening $E(B-V)$ for our sample from the three-dimensional dust map based on Pan-STARRS DR1 \citep{2015ApJ...810...25G}. 
Figure \ref{hrd.fig} shows the positions of the 719 systems in our sample with well-determined Keplerian orbital solutions in the Hertzsprung–Russell (HR) diagram.

\subsection{Mass Determination}

Approximately 99\% of the systems in our sample have spectroscopic observations from LAMOST DR13 or APOGEE DR19. 
For systems observed by LAMOST DR13, we adopted the atmospheric parameters from \cite{2026ApJS..287...24M}, who derived these parameters from the LRS spectra using the Total Differential Spectral Model (TDSM). 
For systems with APOGEE DR19 observations, we adopted the atmospheric parameter estimates from the APOGEE Stellar Parameter and Chemical Abundance Pipeline \citep[ASPCAP;][]{2016AJ....151..144G}. 
Given the possible systematic offsets between the LAMOST and APOGEE parameter scales, we used the atmospheric parameters derived from individual-epoch spectra in the subsequent analysis.

Based on these atmospheric parameters, we calculated the gravitational masses of the visible stars in our sample from the {\it Gaia} magnitudes ($G$, $G_{\rm BP}$, $G_{\rm RP}$), distances, and extinction, following $M = gR^2/G$ \citep[see details in][]{2022ApJ...938...78L}. 
For each set of atmospheric parameters, we adopted the mean of the three mass estimates derived from the {\it Gaia} magnitudes as the final value.
It should be noted that the gravitational mass is sensitive to the estimates of log$g$ and distance. 
Consequently, a fraction of the sources in our sample have unreliable mass estimates. 
Accordingly, we excluded sources with estimated masses greater than $3 M_{\odot}$ from our final results.

\subsection{RV Fitting}

We performed Keplerian orbital fits for our sample using the following RV model:
\begin{equation}
{\rm RV} = K_{1}\left[\cos\left(\nu + \omega\right) + e\cos\omega\right] + \gamma,
\end{equation}
where $K_{1}$ is the RV semi-amplitude of the visible star, $e$ is the eccentricity, $\nu$ is the true anomaly, $\omega$ is the argument of periastron, and $\gamma$ is the systemic velocity. 
Taking the orbital periods from the NTBO table as initial values, we fitted the RV data of each source in our sample. 
We then applied the following three criteria to make a preliminary selection of possible compact object candidates:
\begin{enumerate}
\item the mean absolute residual between the observed RVs and the best-fit RV curve is less than 5 km/s;
\item the RV semi-amplitude of visible star is detected at a significance of $K_{1}/\sigma_{K_{1}} \geq 3$ km/s;
\item the mass function derived from the fitted orbital parameters exceeds $0.1 M_{\odot}$.
\end{enumerate}
For systems satisfying these three criteria, we visually inspected the results and removed those with poor fits.
Finally, a total of 719 systems with well-determined Keplerian orbital solutions were obtained.
It is worth noting that systematic offsets among different spectroscopic surveys were not taken into account during the RV fitting. 
Consequently, a fraction of the systems may still have been missed after the several rounds of selection. 
As an example, the RV fitting results for several systems are presented in Figure \ref{rvfitting_for_10system.fig}.

\begin{figure*}
    \center
    \includegraphics[width=0.98\textwidth]{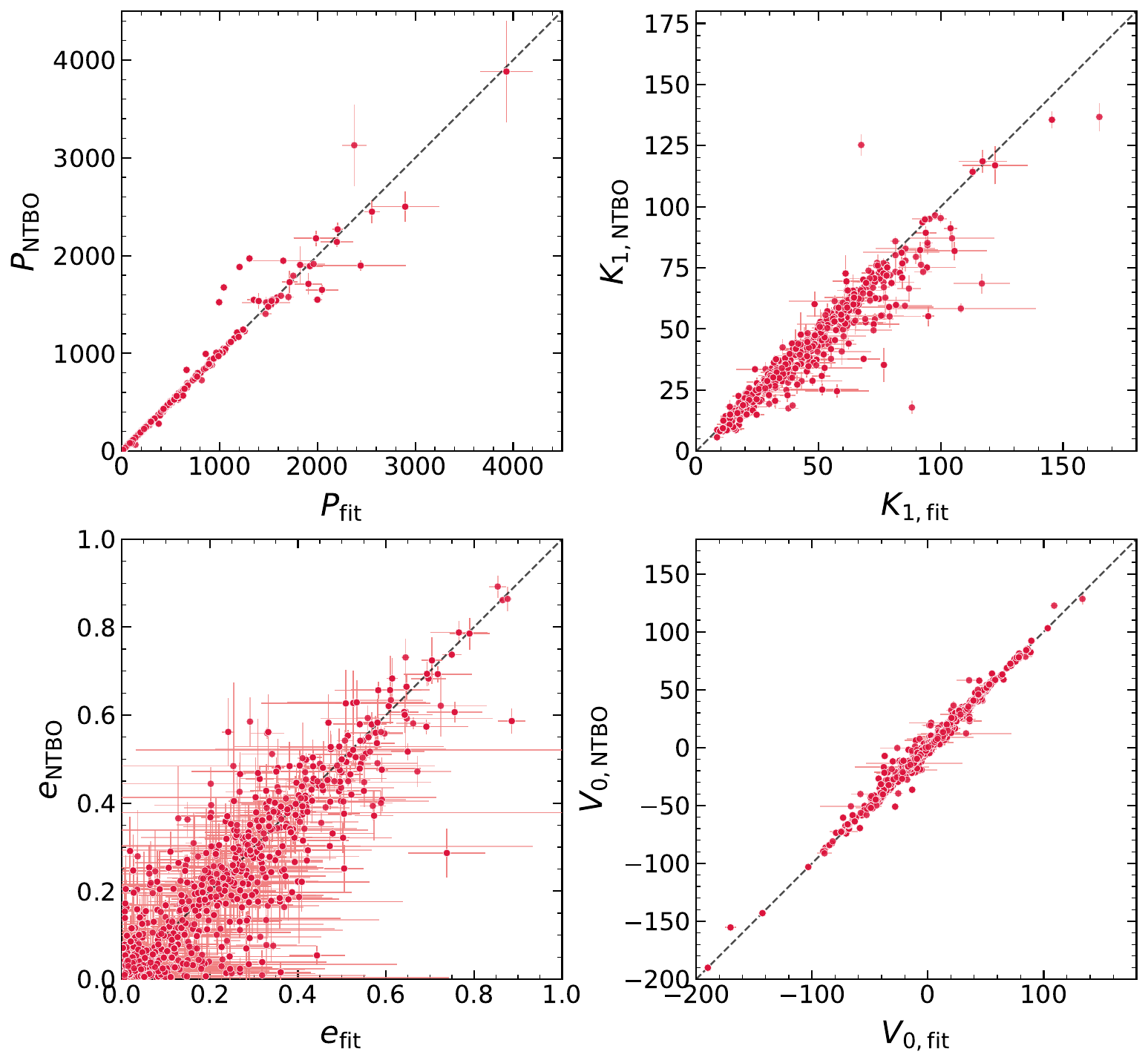}
    \caption{Comparison between orbital parameters derived from RV fitting and those from the {\it Gaia} DR4 NTBO table.} 
    \label{orbital_comparison.fig}
\end{figure*}

Figure \ref{orbital_comparison.fig} compares the orbital parameters obtained from our RV fitting with those listed in the NTBO table. 
Overall, the two sets of parameters agree closely. 
For systems with orbital periods shorter than 1400 days, the periods derived from our RV fits are in good agreement with the NTBO values. 
For systems with periods longer than 1400 days, the fitted periods exhibit a scatter relative to the NTBO values, which can be attributed to the limited temporal baseline of the available RV observations.
Table \ref{tab:orbital_parms} lists the orbital parameters of these 719 systems derived from the radial RV fitting.

\begin{table*}[htbp]
\centering
\caption{Orbital parameters of the 719 binaries in our sample derived from RV fitting.}
\label{tab:orbital_parms}
\begin{center}
\begin{tabular}{lcccc}
\toprule
{\it Gaia} DR4 ID & $P_{\mathrm{orb}}$ (d) & $e$ & $K_{\mathrm{1}}$ (km/s) & $f(M)$ ($M_{\odot}$) \\
\hline
460498563758448512 & 98.36 $\pm$ 0.04 & 0.079 $\pm$ 0.024 & 67.48 $\pm$ 1.49 & 3.10 $\pm$ 0.20 \\
458639701918461056 & 4.91 $\pm$ 0.01 & 0.033 $\pm$ 0.008 & 145.46 $\pm$ 1.05 & 1.56 $\pm$ 0.03 \\
199549510629063040 & 3.32 $\pm$ 0.01 & 0.047 $\pm$ 0.006 & 164.85 $\pm$ 1.08 & 1.53 $\pm$ 0.03 \\
4021764258798413056 & 625.79 $\pm$ 5.56 & 0.503 $\pm$ 0.111 & 32.28 $\pm$ 1.70 & 1.41 $\pm$ 0.50 \\
258204779480941440 & 137.92 $\pm$ 0.02 & 0.056 $\pm$ 0.012 & 45.59 $\pm$ 0.99 & 1.35 $\pm$ 0.09 \\
450156999764024576 & 13.95 $\pm$ 0.01 & 0.067 $\pm$ 0.029 & 97.68 $\pm$ 0.58 & 1.34 $\pm$ 0.03 \\
3425577610762832384 & 882.43 $\pm$ 6.23 & 0.056 $\pm$ 0.061 & 24.01 $\pm$ 1.19 & 1.26 $\pm$ 0.18 \\
2102398689102832768 & 1577.35 $\pm$ 11.87 & 0.400 $\pm$ 0.115 & 19.29 $\pm$ 3.10 & 0.90 $\pm$ 0.29 \\
4159330274608577536 & 73.51 $\pm$ 0.04 & 0.422 $\pm$ 0.020 & 54.13 $\pm$ 2.43 & 0.90 $\pm$ 0.10 \\
151763601413057152 & 19.53 $\pm$ 0.01 & 0.059 $\pm$ 0.010 & 72.14 $\pm$ 0.45 & 0.76 $\pm$ 0.01 \\
1030049156057533184 & 163.20 $\pm$ 0.51 & 0.649 $\pm$ 0.038 & 46.65 $\pm$ 3.05 & 0.75 $\pm$ 0.19 \\
447622629760600960 & 288.65 $\pm$ 1.72 & 0.336 $\pm$ 0.026 & 30.71 $\pm$ 0.67 & 0.72 $\pm$ 0.04 \\
843648984160701824 & 3931.44 $\pm$ 266.58 & 0.372 $\pm$ 0.092 & 12.84 $\pm$ 2.00 & 0.69 $\pm$ 0.26 \\
604749193621306112 & 15.66 $\pm$ 0.01 & 0.113 $\pm$ 0.016 & 73.04 $\pm$ 4.29 & 0.62 $\pm$ 0.11 \\
3798169910636154368 & 48.44 $\pm$ 0.05 & 0.174 $\pm$ 0.052 & 50.19 $\pm$ 2.09 & 0.61 $\pm$ 0.06 \\
3217369179781083904 & 13.30 $\pm$ 0.01 & 0.242 $\pm$ 0.014 & 76.75 $\pm$ 0.90 & 0.57 $\pm$ 0.02 \\
664000161551200896 & 31.68 $\pm$ 0.01 & 0.304 $\pm$ 0.042 & 57.41 $\pm$ 6.26 & 0.54 $\pm$ 0.15 \\
3950870429099160704 & 30.45 $\pm$ 0.02 & 0.275 $\pm$ 0.127 & 57.55 $\pm$ 13.11 & 0.53 $\pm$ 0.31 \\
469618600393556096 & 581.48 $\pm$ 2.19 & 0.463 $\pm$ 0.029 & 23.21 $\pm$ 0.82 & 0.52 $\pm$ 0.07 \\
255290523910817024 & 226.98 $\pm$ 0.21 & 0.221 $\pm$ 0.013 & 28.64 $\pm$ 0.45 & 0.51 $\pm$ 0.02 \\
50362069256284544 & 50.25 $\pm$ 0.02 & 0.245 $\pm$ 0.112 & 47.55 $\pm$ 12.21 & 0.51 $\pm$ 0.35 \\
3811047562619520384 & 1240.49 $\pm$ 16.93 & 0.170 $\pm$ 0.075 & 16.00 $\pm$ 1.90 & 0.50 $\pm$ 0.16 \\
2546630699873483008 & 1254.71 $\pm$ 8.28 & 0.145 $\pm$ 0.036 & 15.84 $\pm$ 0.45 & 0.50 $\pm$ 0.04 \\
441708116198062976 & 542.19 $\pm$ 13.49 & 0.341 $\pm$ 0.071 & 21.71 $\pm$ 1.50 & 0.48 $\pm$ 0.08 \\
2126832448810860160 & 208.30 $\pm$ 0.42 & 0.293 $\pm$ 0.017 & 29.35 $\pm$ 0.42 & 0.48 $\pm$ 0.02 \\
459393898169205248 & 325.02 $\pm$ 0.36 & 0.548 $\pm$ 0.015 & 28.66 $\pm$ 0.56 & 0.46 $\pm$ 0.02 \\
2580659553960529024 & 499.70 $\pm$ 1.65 & 0.294 $\pm$ 0.035 & 21.72 $\pm$ 0.73 & 0.46 $\pm$ 0.04 \\
2066079728388293632 & 233.10 $\pm$ 1.14 & 0.564 $\pm$ 0.097 & 32.41 $\pm$ 4.46 & 0.46 $\pm$ 0.26 \\
3369650676940260992 & 306.19 $\pm$ 1.86 & 0.419 $\pm$ 0.035 & 26.85 $\pm$ 1.62 & 0.46 $\pm$ 0.09 \\
459792402416078080 & 575.85 $\pm$ 11.08 & 0.299 $\pm$ 0.057 & 20.64 $\pm$ 3.26 & 0.46 $\pm$ 0.20 \\
\hline
\end{tabular}
\end{center}
NOTE. This table is available in its entirety in machine-readable and Virtual Observatory (VO) forms in the online journal. A portion is shown here for guidance regarding its form and content.
\end{table*}

\section{Discussion}
\label{sec:discussion}

\subsection{Mass measurements of the companions}

\begin{figure*}
    \center
    \includegraphics[width=0.98\textwidth]{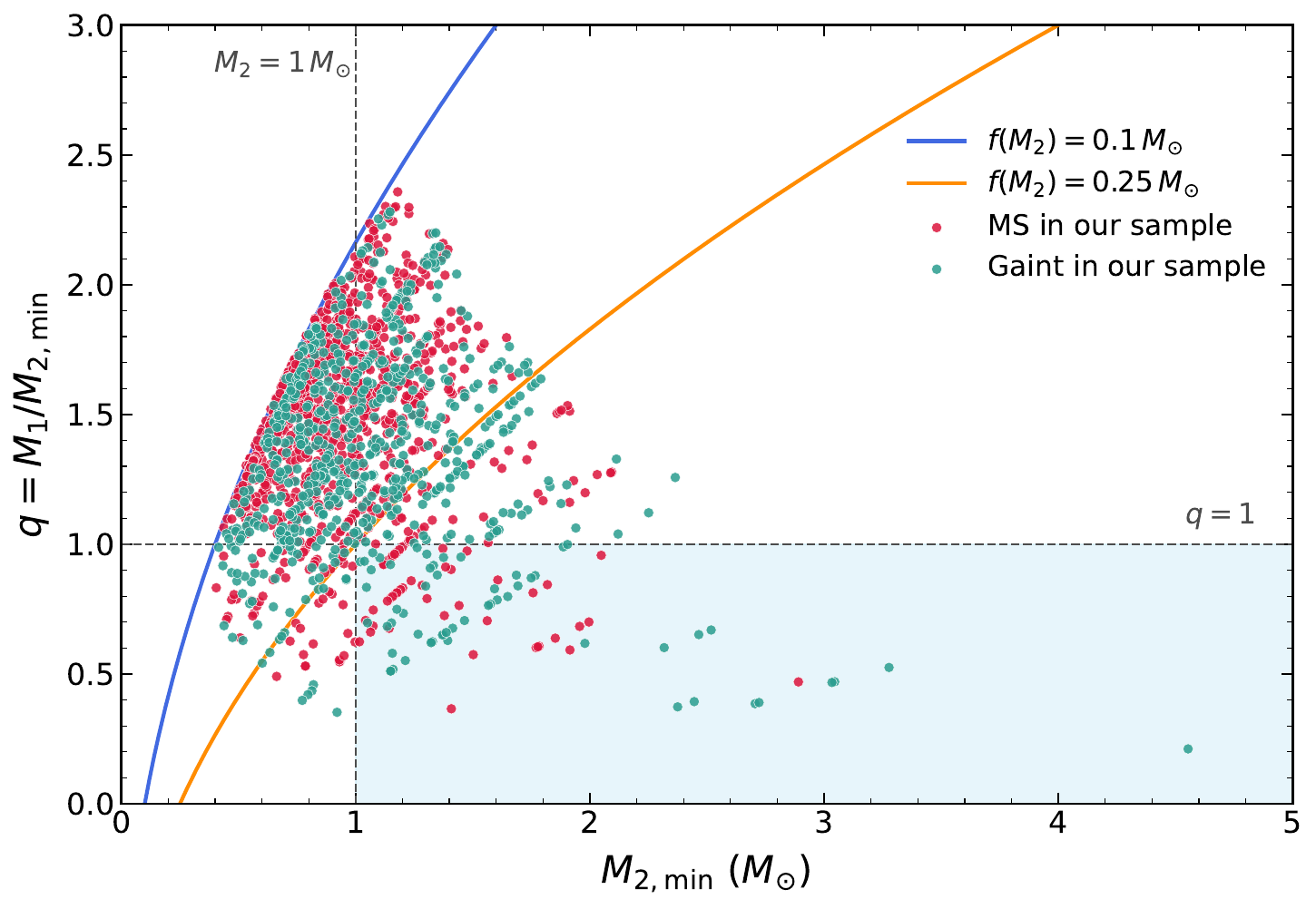}
    \caption{Distribution of the minimum mass of companion and the corresponding mass ratio for the 719 systems in our sample. Red and green points represent systems whose visible stars are main-sequence stars and giants, respectively. The blue shaded area marks our selection region for high-confidence compact object candidates.} 
    \label{M2_vs_q.fig}
\end{figure*}

Based on the orbital parameters derived from the RV fitting, we calculated the mass functions of these 719 systems as follows:
\begin{equation}
    f(M_{2}) = \frac{M_{2} \, \sin^{3} i}{(1+q)^{2}}
             = \frac{P \, K_{1}^{3} \, (1-e^{2})^{3/2}}{2\pi G},
\label{eq5}
\end{equation}
\noindent
where $M_{1}$ and $M_{2}$ are the masses of the visible star and its companion, $q = M_{1}/M_{2}$ is the mass ratio, and $i$ is the orbital inclination.
Combining the mass function with the mass of the visible star, we derived the minimum mass of companion by assuming an edge-on orbit ($i = 90^{\circ}$).
Figure \ref{M2_vs_q.fig} shows the distribution of the minimum mass of companion and the corresponding mass ratios for these systems.
Stars with several atmospheric parameter and mass measurements (Table \ref{tab:massive_candidates}) are shown with multiple points.
The mass functions of most systems lie between $0.1$ and $0.25\,M_{\odot}$, suggesting these systems may harbor relatively low-mass compact objects.
Only 130 systems have a mass function greater than $0.25\,M_{\odot}$, indicating the presence of a compact object with a mass greater than $1\,M_{\odot}$ if the visible star is a solar-type star.

\begin{table*}[htbp]
\centering
\caption{Stellar parameters of the visible stars and minimum masses of companions for the 33 high-confidence candidates.}
\label{tab:massive_candidates}
\begin{tabular}{lccccccc}
\toprule
{\it Gaia} DR4 ID & $T_{\mathrm{eff}}$ (K) & $\log g$ & [Fe/H] & $M_1$ ($M_{\odot}$) & $M_{2,\min}$ ($M_{\odot}$) & Survey & Flag \\
\hline
151763601413057152 & 4686 $\pm$ 143 & 2.53 $\pm$ 0.83 & -0.54 $\pm$ 0.36 & 1.22 $\pm$ 0.13 & 1.98 $\pm$ 0.02 & LAMOST DR13 & new candidate \\
\hline
50362069256284544 & 4712 $\pm$ 11 & 2.47 $\pm$ 0.04 & -0.62 $\pm$ 0.02 & 1.32 $\pm$ 0.04 & 1.65 $\pm$ 0.60 & LAMOST DR13 & new candidate \\
\hline
3798169910636154368 & 5204 $\pm$ 28 & 4.69 $\pm$ 0.15 & -1.72 $\pm$ 0.08 & 0.86 $\pm$ 0.01 & 1.50 $\pm$ 0.09 & LAMOST DR13 & new candidate \\
\hline
322809741968476672 & 6138 $\pm$ 4 & 3.79 $\pm$ 0.04 & 0.06 $\pm$ 0.02 & 1.44 $\pm$ 0.01 & 1.48 $\pm$ 0.25 & LAMOST DR13 & new candidate \\
\hline
668547707285277440 & 4271 $\pm$ 14 & 4.95 $\pm$ 0.03 & -0.06 $\pm$ 0.04 & 1.27 $\pm$ 0.02 & 1.41 $\pm$ 0.12 & LAMOST DR13 & new candidate \\
\hline
469618600393556096 & 4270 $\pm$ 9 & 1.90 $\pm$ 0.05 & -0.15 $\pm$ 0.02 & 0.88 $\pm$ 0.02 & 1.39 $\pm$ 0.10 & LAMOST DR13 & new candidate \\
\hline
148212758675173376 & 6192 $\pm$ 14 & 3.96 $\pm$ 0.13 & -0.27 $\pm$ 0.06 & 1.35 $\pm$ 0.23 & 1.37 $\pm$ 0.39 & LAMOST DR13 & new candidate \\
\hline
2077800002648034944 & 4630 $\pm$ 20 & 2.32 $\pm$ 0.11 & -0.15 $\pm$ 0.05 & 1.25 $\pm$ 0.01 & 1.30 $\pm$ 0.21 & LAMOST DR13 & new candidate \\
\hline
1435099279702327552 & 4692 $\pm$ 11 & 2.48 $\pm$ 0.03 & -0.08 $\pm$ 0.01 & 1.25 $\pm$ 0.03 & 1.26 $\pm$ 0.32 & APOGEE DR19 & new candidate \\
\hline
3101860398047831808 & 4570 $\pm$ 12 & 2.15 $\pm$ 0.03 & -0.36 $\pm$ 0.01 & 1.05 $\pm$ 0.06 & 1.10 $\pm$ 0.03 & APOGEE DR19 & new candidate \\
\hline
922165182516306816 & 5880 $\pm$ 59 & 4.53 $\pm$ 0.03 & -0.02 $\pm$ 0.01 & 0.80 $\pm$ 0.07 & 1.08 $\pm$ 0.03 & APOGEE DR19 & new candidate \\
\hline
573214001843189888 & 4922 $\pm$ 14 & 3.15 $\pm$ 0.03 & -0.09 $\pm$ 0.01 & 0.96 $\pm$ 0.02 & 1.07 $\pm$ 0.32 & APOGEE DR19 & new candidate \\
\hline
3371448618966873472 & 4210 $\pm$ 11 & 1.94 $\pm$ 0.06 & -1.01 $\pm$ 0.02 & 0.73 $\pm$ 0.03 & 1.05 $\pm$ 0.23 & LAMOST DR13 & new candidate \\
\hline
3021073368874808064 & 4774 $\pm$ 16 & 2.42 $\pm$ 0.05 & -0.40 $\pm$ 0.03 & 0.95 $\pm$ 0.04 & 1.02 $\pm$ 0.22 & LAMOST DR13 & new candidate \\
\hline
664000161551200896 & 6729 $\pm$ 54 & 3.59 $\pm$ 0.04 & -0.11 $\pm$ 0.01 & 1.10 $\pm$ 0.12 & 1.56 $\pm$ 0.24 & APOGEE DR19 & new candidate \\
\hline
\multirow{2}{*}{1030049156057533184} & 5610 $\pm$ 32 & 4.26 $\pm$ 0.03 & -0.16 $\pm$ 0.01 & 1.14 $\pm$ 0.01 & 1.92 $\pm$ 0.28 & APOGEE DR19 & \multirow{2}{*}{new candidate} \\
 & 5497 $\pm$ 245 & 3.87 $\pm$ 1.93 & -0.60 $\pm$ 0.80 & 0.52 $\pm$ 0.01 & 1.41 $\pm$ 0.23 & LAMOST DR13 &  \\
\hline
\multirow{2}{*}{902592054475451776} & 4849 $\pm$ 22 & 3.17 $\pm$ 0.03 & -0.07 $\pm$ 0.01 & 1.38 $\pm$ 0.01 & 1.45 $\pm$ 0.53 & APOGEE DR19 & \multirow{2}{*}{new candidate} \\
 & 4862 $\pm$ 16 & 3.11 $\pm$ 0.03 & -0.09 $\pm$ 0.01 & 1.19 $\pm$ 0.01 & 1.35 $\pm$ 0.51 & APOGEE DR19 &  \\
\hline
\multirow{2}{*}{1521368576924843264} & 4768 $\pm$ 7 & 2.73 $\pm$ 0.03 & -0.34 $\pm$ 0.01 & 1.09 $\pm$ 0.02 & 1.30 $\pm$ 0.17 & LAMOST DR13 & \multirow{2}{*}{new candidate} \\
 & 4585 $\pm$ 9 & 2.54 $\pm$ 0.03 & -0.33 $\pm$ 0.01 & 0.88 $\pm$ 0.01 & 1.18 $\pm$ 0.16 & APOGEE DR19 &  \\
\hline
\multirow{2}{*}{244409928641604608} & 4737 $\pm$ 13 & 2.23 $\pm$ 0.07 & -0.10 $\pm$ 0.03 & 1.06 $\pm$ 0.05 & 1.15 $\pm$ 0.58 & LAMOST DR13 & \multirow{2}{*}{new candidate} \\
 & 4711 $\pm$ 11 & 2.13 $\pm$ 0.05 & -0.15 $\pm$ 0.03 & 0.87 $\pm$ 0.04 & 1.05 $\pm$ 0.54 & LAMOST DR13 &  \\
\hline
\multirow{2}{*}{3418960852865309312} & 4644 $\pm$ 12 & 2.76 $\pm$ 0.03 & -0.09 $\pm$ 0.01 & 1.04 $\pm$ 0.03 & 1.07 $\pm$ 0.24 & APOGEE DR19 & \multirow{2}{*}{new candidate} \\
 & 4660 $\pm$ 8 & 2.74 $\pm$ 0.03 & -0.11 $\pm$ 0.01 & 0.97 $\pm$ 0.03 & 1.04 $\pm$ 0.23 & APOGEE DR19 &  \\
\hline
\multirow{2}{*}{1559969921916420736} & 5202 $\pm$ 8 & 4.50 $\pm$ 0.05 & -0.03 $\pm$ 0.02 & 0.70 $\pm$ 0.02 & 1.06 $\pm$ 0.31 & LAMOST DR13 & \multirow{2}{*}{new candidate} \\
 & 5246 $\pm$ 6 & 4.47 $\pm$ 0.03 & -0.06 $\pm$ 0.02 & 0.63 $\pm$ 0.02 & 1.02 $\pm$ 0.30 & LAMOST DR13 &  \\
\hline
\multirow{3}{*}{2102398689102832768} & 4707 $\pm$ 16 & 2.61 $\pm$ 0.08 & 0.05 $\pm$ 0.04 & 1.69 $\pm$ 0.01 & 2.52 $\pm$ 0.45 & LAMOST DR13 & \multirow{3}{*}{new candidate} \\
 & 4722 $\pm$ 3 & 2.60 $\pm$ 0.02 & 0.07 $\pm$ 0.01 & 1.61 $\pm$ 0.01 & 2.46 $\pm$ 0.45 & LAMOST DR13 &  \\
 & 4716 $\pm$ 4 & 2.54 $\pm$ 0.02 & 0.09 $\pm$ 0.01 & 1.39 $\pm$ 0.01 & 2.32 $\pm$ 0.43 & LAMOST DR13 &  \\
\hline
\multirow{3}{*}{3950870429099160704} & 6372 $\pm$ 326 & 4.13 $\pm$ 0.09 & -0.17 $\pm$ 0.02 & 1.96 $\pm$ 0.05 & 2.05 $\pm$ 0.59 & APOGEE DR19 & \multirow{3}{*}{new candidate} \\
 & 6137 $\pm$ 6 & 3.96 $\pm$ 0.06 & -0.13 $\pm$ 0.03 & 1.54 $\pm$ 0.01 & 1.82 $\pm$ 0.54 & LAMOST DR13 &  \\
 & 6076 $\pm$ 42 & 3.91 $\pm$ 0.04 & -0.21 $\pm$ 0.01 & 1.43 $\pm$ 0.01 & 1.76 $\pm$ 0.53 & APOGEE DR19 &  \\
\hline
\multirow{3}{*}{1378880906577174528} & 5589 $\pm$ 29 & 4.01 $\pm$ 0.03 & -0.51 $\pm$ 0.01 & 1.26 $\pm$ 0.01 & 1.38 $\pm$ 0.37 & APOGEE DR19 & \multirow{3}{*}{new candidate} \\
 & 5618 $\pm$ 40 & 3.95 $\pm$ 0.04 & -0.52 $\pm$ 0.01 & 1.08 $\pm$ 0.01 & 1.28 $\pm$ 0.35 & APOGEE DR19 &  \\
 & 5547 $\pm$ 9 & 3.76 $\pm$ 0.08 & -0.51 $\pm$ 0.03 & 0.74 $\pm$ 0.01 & 1.07 $\pm$ 0.31 & LAMOST DR13 &  \\
\hline
\multirow{3}{*}{1331600291674769408} & 4670 $\pm$ 21 & 2.55 $\pm$ 0.04 & -0.45 $\pm$ 0.01 & 1.31 $\pm$ 0.02 & 1.38 $\pm$ 0.51 & APOGEE DR19 & \multirow{3}{*}{new candidate} \\
 & 4664 $\pm$ 19 & 2.52 $\pm$ 0.04 & -0.45 $\pm$ 0.01 & 1.22 $\pm$ 0.02 & 1.33 $\pm$ 0.50 & APOGEE DR19 &  \\
 & 4641 $\pm$ 11 & 2.50 $\pm$ 0.03 & -0.48 $\pm$ 0.01 & 1.20 $\pm$ 0.02 & 1.32 $\pm$ 0.50 & APOGEE DR19 &  \\
 \hline
\multirow{3}{*}{1434066322887732992} & 4386 $\pm$ 9 & 1.92 $\pm$ 0.03 & -0.67 $\pm$ 0.01 & 0.88 $\pm$ 0.02 & 1.20 $\pm$ 0.34 & APOGEE DR19 & \multirow{3}{*}{new candidate} \\
 & 4376 $\pm$ 8 & 1.87 $\pm$ 0.03 & -0.68 $\pm$ 0.01 & 0.80 $\pm$ 0.02 & 1.15 $\pm$ 0.33 & APOGEE DR19 &  \\
 & 4385 $\pm$ 9 & 1.86 $\pm$ 0.04 & -0.71 $\pm$ 0.01 & 0.78 $\pm$ 0.02 & 1.14 $\pm$ 0.33 & APOGEE DR19 &  \\
 \hline
\multirow{4}{*}{2126832448810860160} & 4844 $\pm$ 6 & 3.19 $\pm$ 0.03 & 0.05 $\pm$ 0.02 & 1.90 $\pm$ 0.02 & 1.90 $\pm$ 0.05 & LAMOST DR13 & \multirow{4}{*}{new candidate} \\
 & 4884 $\pm$ 13 & 3.20 $\pm$ 0.08 & 0.05 $\pm$ 0.04 & 1.87 $\pm$ 0.03 & 1.89 $\pm$ 0.05 & LAMOST DR13 &  \\
 & 4736 $\pm$ 15 & 3.03 $\pm$ 0.03 & 0.08 $\pm$ 0.01 & 1.49 $\pm$ 0.01 & 1.69 $\pm$ 0.04 & APOGEE DR19 &  \\
 & 4790 $\pm$ 22 & 3.01 $\pm$ 0.12 & 0.19 $\pm$ 0.05 & 1.32 $\pm$ 0.01 & 1.59 $\pm$ 0.04 & LAMOST DR13 &  \\
\hline
\end{tabular}
\end{table*}

\begin{table*}[htbp]
\centering
\caption{Continued.}
\begin{tabular}{lccccccc}
\toprule
{\it Gaia} DR4 ID & $T_{\mathrm{eff}}$ (K) & $\log g$ & [Fe/H] & $m_1$ ($M_{\odot}$) & $m_{2,\min}$ ($M_{\odot}$) & Survey & Flag \\
\hline
\multirow{5}{*}{4021764258798413056} & 4938 $\pm$ 16 & 3.39 $\pm$ 0.11 & -0.50 $\pm$ 0.04 & 1.72 $\pm$ 0.02 & 3.28 $\pm$ 0.69 & LAMOST DR13 & \multirow{5}{*}{new candidate} \\
 & 4805 $\pm$ 13 & 3.25 $\pm$ 0.03 & -0.42 $\pm$ 0.01 & 1.43 $\pm$ 0.01 & 3.05 $\pm$ 0.66 & APOGEE DR19 &  \\
 & 4963 $\pm$ 19 & 3.31 $\pm$ 0.13 & -0.42 $\pm$ 0.06 & 1.42 $\pm$ 0.02 & 3.03 $\pm$ 0.66 & LAMOST DR13 &  \\
 & 4844 $\pm$ 30 & 3.13 $\pm$ 0.17 & -0.45 $\pm$ 0.08 & 1.06 $\pm$ 0.01 & 2.72 $\pm$ 0.62 & LAMOST DR13 &  \\
 & 4729 $\pm$ 69 & 3.07 $\pm$ 0.39 & -0.57 $\pm$ 0.17 & 1.04 $\pm$ 0.02 & 2.71 $\pm$ 0.62 & LAMOST DR13 &  \\
\hline
\multirow{5}{*}{2580659553960529024} & 5582 $\pm$ 14 & 3.77 $\pm$ 0.10 & -0.24 $\pm$ 0.04 & 1.39 $\pm$ 0.05 & 1.61 $\pm$ 0.08 & LAMOST DR13 & \multirow{5}{*}{new candidate} \\
 & 5401 $\pm$ 2 & 3.61 $\pm$ 0.02 & -0.39 $\pm$ 0.01 & 1.10 $\pm$ 0.02 & 1.44 $\pm$ 0.07 & LAMOST DR13 &  \\
 & 5420 $\pm$ 2 & 3.57 $\pm$ 0.02 & -0.35 $\pm$ 0.01 & 1.00 $\pm$ 0.02 & 1.38 $\pm$ 0.07 & LAMOST DR13 &  \\
 & 5046 $\pm$ 14 & 3.34 $\pm$ 0.03 & -0.45 $\pm$ 0.01 & 0.83 $\pm$ 0.02 & 1.27 $\pm$ 0.07 & APOGEE DR19 &  \\
 & 5004 $\pm$ 12 & 3.24 $\pm$ 0.03 & -0.50 $\pm$ 0.01 & 0.67 $\pm$ 0.02 & 1.16 $\pm$ 0.06 & APOGEE DR19 &  \\
\hline
\multirow{6}{*}{843648984160701824} & 5430 $\pm$ 10 & 4.63 $\pm$ 0.05 & -0.55 $\pm$ 0.02 & 1.40 $\pm$ 0.05 & 2.00 $\pm$ 0.42 & LAMOST DR13 & \multirow{6}{*}{new candidate} \\
 & 5425 $\pm$ 6 & 4.61 $\pm$ 0.03 & -0.54 $\pm$ 0.01 & 1.34 $\pm$ 0.05 & 1.96 $\pm$ 0.41 & LAMOST DR13 &  \\
 & 5406 $\pm$ 8 & 4.55 $\pm$ 0.05 & -0.57 $\pm$ 0.02 & 1.18 $\pm$ 0.04 & 1.85 $\pm$ 0.40 & LAMOST DR13 &  \\
 & 5441 $\pm$ 33 & 4.53 $\pm$ 0.20 & -0.53 $\pm$ 0.09 & 1.08 $\pm$ 0.04 & 1.78 $\pm$ 0.39 & LAMOST DR13 &  \\
 & 5415 $\pm$ 6 & 4.51 $\pm$ 0.03 & -0.58 $\pm$ 0.02 & 1.08 $\pm$ 0.04 & 1.78 $\pm$ 0.39 & LAMOST DR13 &  \\
 & 4694 $\pm$ 22 & 4.20 $\pm$ 0.04 & -0.73 $\pm$ 0.01 & 1.07 $\pm$ 0.07 & 1.77 $\pm$ 0.38 & APOGEE DR19 &  \\
\hline
\multirow{9}{*}{609120272034206208} & 6116 $\pm$ 3 & 4.30 $\pm$ 0.03 & -0.29 $\pm$ 0.01 & 1.19 $\pm$ 0.03 & 1.20 $\pm$ 0.04 & LAMOST DR13 & \multirow{9}{*}{new candidate} \\
 & 6134 $\pm$ 6 & 4.29 $\pm$ 0.05 & -0.25 $\pm$ 0.02 & 1.16 $\pm$ 0.03 & 1.19 $\pm$ 0.04 & LAMOST DR13 &  \\
 & 6121 $\pm$ 6 & 4.28 $\pm$ 0.06 & -0.27 $\pm$ 0.03 & 1.14 $\pm$ 0.03 & 1.18 $\pm$ 0.04 & LAMOST DR13 &  \\
 & 6166 $\pm$ 3 & 4.29 $\pm$ 0.03 & -0.24 $\pm$ 0.01 & 1.12 $\pm$ 0.03 & 1.17 $\pm$ 0.04 & LAMOST DR13 &  \\
 & 6155 $\pm$ 6 & 4.28 $\pm$ 0.06 & -0.21 $\pm$ 0.03 & 1.11 $\pm$ 0.03 & 1.16 $\pm$ 0.04 & LAMOST DR13 &  \\
 & 6145 $\pm$ 6 & 4.27 $\pm$ 0.06 & -0.23 $\pm$ 0.03 & 1.10 $\pm$ 0.03 & 1.15 $\pm$ 0.04 & LAMOST DR13 &  \\
 & 6106 $\pm$ 6 & 4.25 $\pm$ 0.05 & -0.24 $\pm$ 0.02 & 1.07 $\pm$ 0.03 & 1.14 $\pm$ 0.04 & LAMOST DR13 &  \\
 & 6159 $\pm$ 6 & 4.25 $\pm$ 0.06 & -0.29 $\pm$ 0.03 & 1.03 $\pm$ 0.03 & 1.12 $\pm$ 0.04 & LAMOST DR13 &  \\
 & 6157 $\pm$ 5 & 4.25 $\pm$ 0.04 & -0.25 $\pm$ 0.02 & 1.03 $\pm$ 0.03 & 1.12 $\pm$ 0.04 & LAMOST DR13 &  \\
 \hline
\multirow{11}{*}{636197326415391232} & 6380 $\pm$ 6 & 4.26 $\pm$ 0.06 & -0.11 $\pm$ 0.03 & 1.06 $\pm$ 0.01 & 1.24 $\pm$ 0.15 & LAMOST DR13 & \multirow{11}{*}{new candidate} \\
 & 6373 $\pm$ 4 & 4.23 $\pm$ 0.04 & -0.10 $\pm$ 0.02 & 1.00 $\pm$ 0.01 & 1.20 $\pm$ 0.15 & LAMOST DR13 &  \\
 & 6365 $\pm$ 7 & 4.22 $\pm$ 0.07 & -0.13 $\pm$ 0.03 & 0.98 $\pm$ 0.01 & 1.19 $\pm$ 0.15 & LAMOST DR13 &  \\
 & 6368 $\pm$ 7 & 4.21 $\pm$ 0.07 & -0.14 $\pm$ 0.03 & 0.96 $\pm$ 0.01 & 1.18 $\pm$ 0.15 & LAMOST DR13 &  \\
 & 6363 $\pm$ 8 & 4.20 $\pm$ 0.08 & -0.15 $\pm$ 0.04 & 0.96 $\pm$ 0.01 & 1.18 $\pm$ 0.15 & LAMOST DR13 &  \\
 & 6356 $\pm$ 6 & 4.20 $\pm$ 0.06 & -0.15 $\pm$ 0.03 & 0.96 $\pm$ 0.01 & 1.18 $\pm$ 0.15 & LAMOST DR13 &  \\
 & 6408 $\pm$ 6 & 4.21 $\pm$ 0.06 & -0.05 $\pm$ 0.03 & 0.94 $\pm$ 0.01 & 1.17 $\pm$ 0.15 & LAMOST DR13 &  \\
 & 6361 $\pm$ 4 & 4.19 $\pm$ 0.04 & -0.10 $\pm$ 0.02 & 0.93 $\pm$ 0.01 & 1.16 $\pm$ 0.14 & LAMOST DR13 &  \\
 & 6403 $\pm$ 7 & 4.20 $\pm$ 0.06 & -0.08 $\pm$ 0.03 & 0.91 $\pm$ 0.01 & 1.15 $\pm$ 0.14 & LAMOST DR13 &  \\
 & 6332 $\pm$ 19 & 4.16 $\pm$ 0.18 & -0.17 $\pm$ 0.08 & 0.89 $\pm$ 0.01 & 1.14 $\pm$ 0.14 & LAMOST DR13 &  \\
 & 6380 $\pm$ 7 & 4.10 $\pm$ 0.07 & -0.09 $\pm$ 0.03 & 0.74 $\pm$ 0.01 & 1.04 $\pm$ 0.13 & LAMOST DR13 &  \\
\hline
\end{tabular}
\end{table*}

\begin{table*}[htbp]
\centering
\caption{Continued.}
\begin{tabular}{lccccccc}
\toprule
{\it Gaia} DR4 ID & $T_{\mathrm{eff}}$ (K) & $\log g$ & [Fe/H] & $m_1$ ($M_{\odot}$) & $m_{2,\min}$ ($M_{\odot}$) & Survey & Flag \\
\hline
\multirow{16}{*}{3811047562619520384} & 4945 $\pm$ 42 & 3.33 $\pm$ 0.30 & -0.19 $\pm$ 0.12 & 1.26 $\pm$ 0.01 & 1.60 $\pm$ 0.27 & LAMOST DR13 & \multirow{16}{*}{new candidate} \\
 & 4895 $\pm$ 19 & 3.29 $\pm$ 0.13 & -0.17 $\pm$ 0.05 & 1.21 $\pm$ 0.01 & 1.58 $\pm$ 0.27 & LAMOST DR13 &  \\
 & 4912 $\pm$ 15 & 3.30 $\pm$ 0.10 & -0.11 $\pm$ 0.04 & 1.20 $\pm$ 0.01 & 1.57 $\pm$ 0.27 & LAMOST DR13 &  \\
 & 4911 $\pm$ 19 & 3.23 $\pm$ 0.13 & -0.15 $\pm$ 0.06 & 1.03 $\pm$ 0.01 & 1.46 $\pm$ 0.26 & LAMOST DR13 &  \\
 & 4907 $\pm$ 35 & 3.20 $\pm$ 0.20 & -0.16 $\pm$ 0.09 & 0.96 $\pm$ 0.01 & 1.41 $\pm$ 0.25 & LAMOST DR13 &  \\
 & 4913 $\pm$ 8 & 3.18 $\pm$ 0.05 & -0.11 $\pm$ 0.02 & 0.92 $\pm$ 0.01 & 1.39 $\pm$ 0.25 & LAMOST DR13 &  \\
 & 4834 $\pm$ 18 & 3.14 $\pm$ 0.03 & -0.06 $\pm$ 0.01 & 0.90 $\pm$ 0.02 & 1.37 $\pm$ 0.25 & APOGEE DR19 &  \\
 & 4892 $\pm$ 13 & 3.16 $\pm$ 0.09 & -0.15 $\pm$ 0.04 & 0.89 $\pm$ 0.01 & 1.37 $\pm$ 0.24 & LAMOST DR13 &  \\
 & 4906 $\pm$ 4 & 3.13 $\pm$ 0.03 & -0.11 $\pm$ 0.01 & 0.83 $\pm$ 0.01 & 1.33 $\pm$ 0.24 & LAMOST DR13 &  \\
 & 4909 $\pm$ 4 & 3.13 $\pm$ 0.03 & -0.15 $\pm$ 0.01 & 0.82 $\pm$ 0.01 & 1.32 $\pm$ 0.24 & LAMOST DR13 &  \\
 & 4887 $\pm$ 6 & 3.12 $\pm$ 0.04 & -0.14 $\pm$ 0.02 & 0.82 $\pm$ 0.01 & 1.32 $\pm$ 0.24 & LAMOST DR13 &  \\
 & 4919 $\pm$ 13 & 3.05 $\pm$ 0.08 & -0.20 $\pm$ 0.04 & 0.67 $\pm$ 0.01 & 1.21 $\pm$ 0.23 & LAMOST DR13 &  \\
 & 4932 $\pm$ 4 & 3.01 $\pm$ 0.02 & -0.20 $\pm$ 0.01 & 0.60 $\pm$ 0.01 & 1.16 $\pm$ 0.22 & LAMOST DR13 &  \\
 & 4833 $\pm$ 87 & 2.95 $\pm$ 0.57 & -0.14 $\pm$ 0.23 & 0.59 $\pm$ 0.01 & 1.15 $\pm$ 0.22 & LAMOST DR13 &  \\
 & 4909 $\pm$ 7 & 2.98 $\pm$ 0.04 & -0.24 $\pm$ 0.02 & 0.59 $\pm$ 0.01 & 1.15 $\pm$ 0.22 & LAMOST DR13 &  \\
 & 4931 $\pm$ 4 & 2.99 $\pm$ 0.03 & -0.25 $\pm$ 0.01 & 0.59 $\pm$ 0.01 & 1.15 $\pm$ 0.22 & LAMOST DR13 &  \\
\hline
\end{tabular}
\end{table*}

\clearpage

\subsection{High-confidence candidates}

In this work, we aim to construct a high-confidence sample of massive ($>1\,M_{\odot}$) compact object candidates. 
Thus, we applied two selection criteria to the 719 systems:
\begin{enumerate}
    \item the minimum mass of companion exceeds $1\,M_{\odot}$;
    \item the mass ratio $M_{1}/M_{2,\rm min} < 1$.
\end{enumerate}
The first criterion ensures that the selected companions satisfy our requirement of being massive compact objects.
The second criterion implies that the companion is likely a compact object, since a normal star more massive than the visible star would be easily detectable.
The blue shaded region in Figure \ref{M2_vs_q.fig} marks the parameter space defined by these two criteria. 
In total, 38 of the 719 systems fall within this region.
Visual inspection of the ZTF and ASAS-SN light curves of these 38 systems revealed eclipses in two binaries ({\it Gaia} DR4 450156999764024576, and 460498563758448512). 
In addition, the mass-gap BH G3435 \citep{2024NatAs...8.1583W}, the supermassive NS G2546 \citep{doi:10.1126/sciadv.aeg3307}, and the ultramassive white dwarf J1111+5515 \citep{2024MNRAS.52711719Y} were all recovered among these 38 systems. 
Table \ref{tab:massive_candidates} lists the stellar parameters of the visible stars and the minimum mass of companion for the remaining 33 systems.

Among the 33 newly discovered systems, two binaries ({\it Gaia} DR4 2102398689102832768 and 4021764258798413056) contain a companion with a mass greater than $2\,M_{\odot}$.
For {\it Gaia} DR4 2102398689102832768, the visible star is a K-type giant with a mass of $1.4$--$1.7\,M_{\odot}$, implying a companion with a minimum mass of $2.3$--$2.5\,M_{\odot}$.
The visible star of {\it Gaia} DR4 4021764258798413056 is a K-type giant with a mass of $1.0$--$1.7\,M_{\odot}$, corresponding to a companion with a minimum mass of $2.7$--$3.3\,M_{\odot}$.
Consequently, both systems are candidates for hosting either a supermassive NS or a mass-gap BH.

Five of the newly discovered systems are inferred to contain a companion with a minimum mass between $1.8$ and $2\,M_{\odot}$.
Among them, the visible stars of {\it Gaia} DR4 1030049156057533184,  3950870429099160704, and 843648984160701824 are all G-type main-sequence stars, suggesting their companions are very likely massive or supermassive NSs.
On the other hand, both {\it Gaia} DR4 151763601413057152 and 2126832448810860160 consist of a K-type giant and a companion with a minimum mass of $1.8\,M_{\odot}$, similar to G2546 \citep{doi:10.1126/sciadv.aeg3307}.
Thus, these two systems may also harbor a supermassive NS.

\section{Summary}  
\label{sec:summary}

In this work, we carried out a systematic search for compact objects in binaries using the NTBO table of {\it Gaia} DR4, with the aim of constructing a high-confidence sample of massive compact object candidates. 
Starting from 356,545 "SB1" and 253,233 "AstroSpectroSB1" systems, we collected multi-epoch RV measurements by cross-matching with several large spectroscopic surveys, including LAMOST, SDSS (SEGUE/BOSS and APOGEE), GALAH, DESI, and RAVE. 
Based on the atmospheric parameters from LAMOST DR13 and APOGEE DR19, we estimated the gravitational masses of the visible stars in these systems from the {\it Gaia} magnitudes.
Taking the orbital periods from the NTBO table as initial values, we performed Keplerian RV fits and then yielded 719 systems with well-determined Keplerian orbital solutions and mass functions greater than $0.1\,M_{\odot}$. 
The orbital parameters derived from our RV fits are in good agreement with those listed in the NTBO table.

From these 719 systems, we constructed a sample of compact object candidates by selecting systems with a minimum mass of companion greater than $1\,M_{\odot}$ and a mass ratio below unity, obtaining 38 candidates. 
Visual inspection of the ZTF and ASAS-SN light curves excluded three eclipsing binaries.
In addition, our selection independently recovers the known mass-gap black hole G3435, the supermassive neutron star G2546, and the ultramassive white dwarf J1111+5515, demonstrating its reliability. 
In total, we newly identified 33 high-confidence compact object candidates in this work. 
Among them, two systems contain a companion with a minimum mass greater than $2\,M_{\odot}$ and five contain a companion with a minimum mass between $1.8\,M_{\odot}$ and $2\,M_{\odot}$, making them candidates for hosting massive neutron stars or mass-gap black holes.
Our sample provides valuable targets for follow-up analysis (e.g., spectral disentangling, spectral energy distribution fitting) to confirm the nature of these compact objects.

\begin{acknowledgements}

This work made use of the data from LAMOST (Large Sky Area Multi-Object Fiber Spectroscopic Telescope, also known as the Guoshoujing Telescope) (https://cstr.cn/31118.02.LAMOST). LAMOST is a Chinese national mega-science facility, operated by National Astronomical Observatories, Chinese Academy of Sciences.
This work made use of the Fourth Data Release of the GALAH Survey. The GALAH Survey is based on data acquired through the Australian Astronomical Observatory. 
This work made use of data from the Dark Energy Spectroscopic Instrument (DESI). DESI is installed on the Mayall 4-meter telescope at Kitt Peak National Observatory, and its construction and operations are managed by the Lawrence Berkeley National Laboratory.
This work made use of data from the Radial Velocity Experiment (RAVE), which was carried out with the 6dF multi-object spectrograph on the 1.2-m UK Schmidt Telescope of the Anglo-Australian Observatory.
SDSS telescopes are located at Apache Point Observatory, funded by the Astrophysical Research Consortium and operated by New Mexico State University, and at Las Campanas Observatory, operated by the Carnegie Institution for Science. 
This work presents results from the European Space Agency (ESA) space mission {\it Gaia}. {\it Gaia} data are being processed by the {\it Gaia} Data Processing and Analysis Consortium (DPAC).

This work was funded by the Strategic Priority Program of the Chinese Academy of Sciences under grant number XDB1160302 (Song Wang), the National Key Research and Development Program of China under grant number 2023YFA1607901 (Song Wang), the National Natural Science Foundation of China (NSFC) under grant number 12588202 (Jifeng Liu), the NSFC under grant number 12273057 (Song Wang), science research grants from the China Manned Space Project (Song Wang), the New Cornerstone Science Foundation through the New Cornerstone Investigator Program and the XPLORER PRIZE (Jifeng Liu), Chongqing Natural Science Foundation under grant number CSTB2023NSCQ-MSX0093 (Xiaohong Yang), the NSFC under grand number 12547101 (Xinlin Zhao), and the Postdoctoral Fellowship Program of China Postdoctoral Science (CPSF) under grant number GZB20250739 (Xinlin Zhao).

\end{acknowledgements}

\bibliography{main}{}
\bibliographystyle{aasjournal}

\clearpage
\appendix
\renewcommand*\thetable{\Alph{section}.\arabic{table}}
\renewcommand*\thefigure{\Alph{section}\arabic{figure}}

\section{The best-fit results of RV fitting}
\label{rvdata.sec}

Here we plotted the best-fit results for seven systems containing a companion with a minimum mass greater than $1.8\,M_{\odot}$.

\setcounter{figure}{0}
\setcounter{table}{0}

\begin{figure}
    \center
    \includegraphics[width=0.45\textwidth]{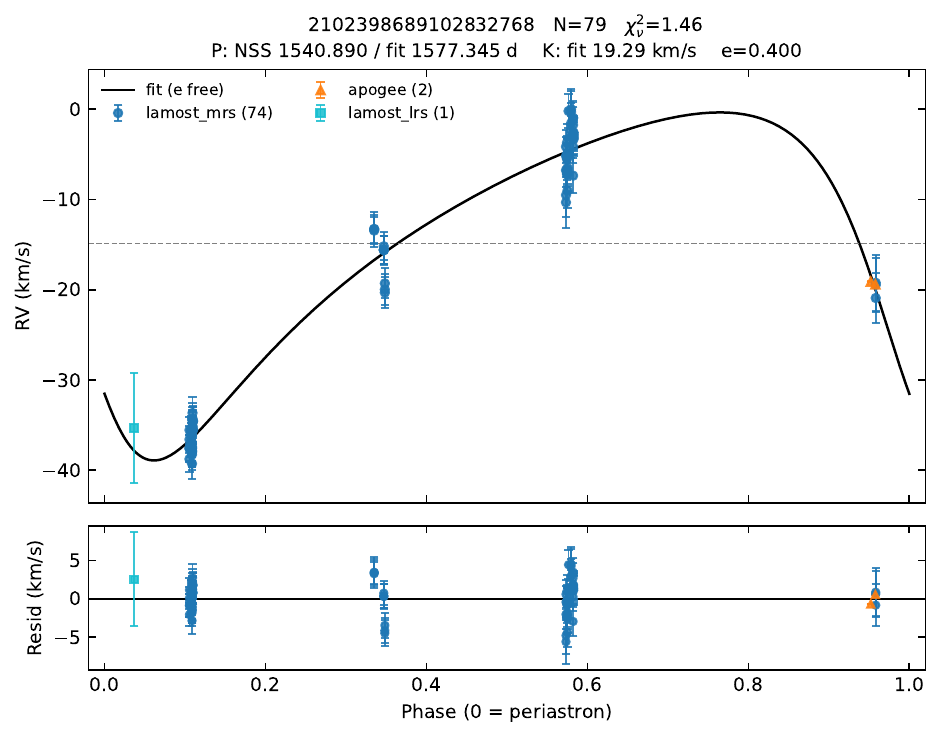}
    \includegraphics[width=0.45\textwidth]{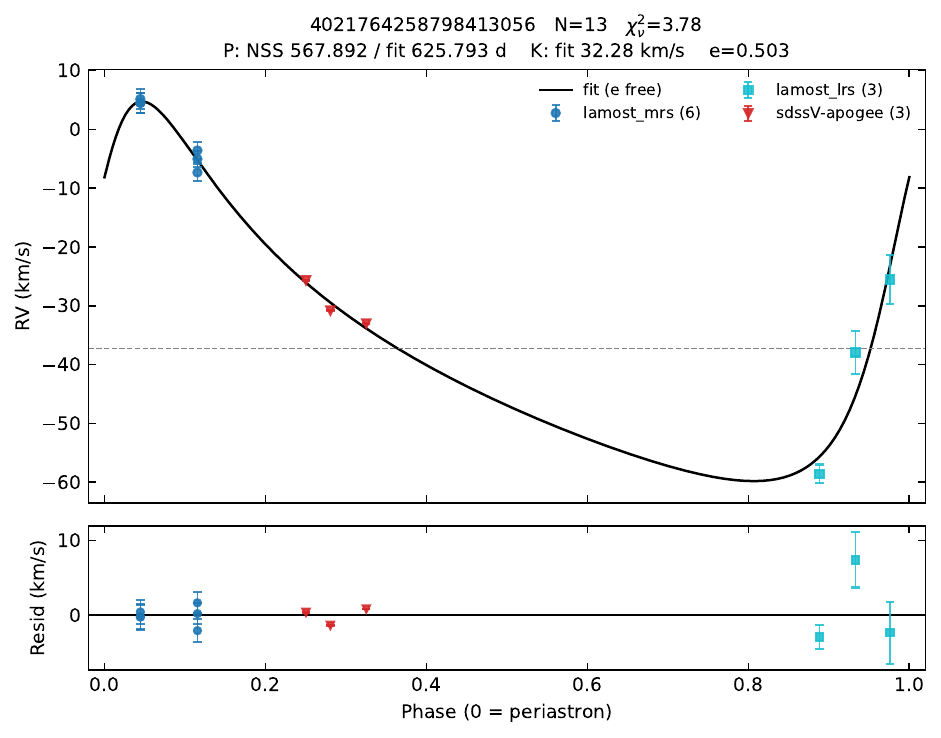}
    \includegraphics[width=0.45\textwidth]{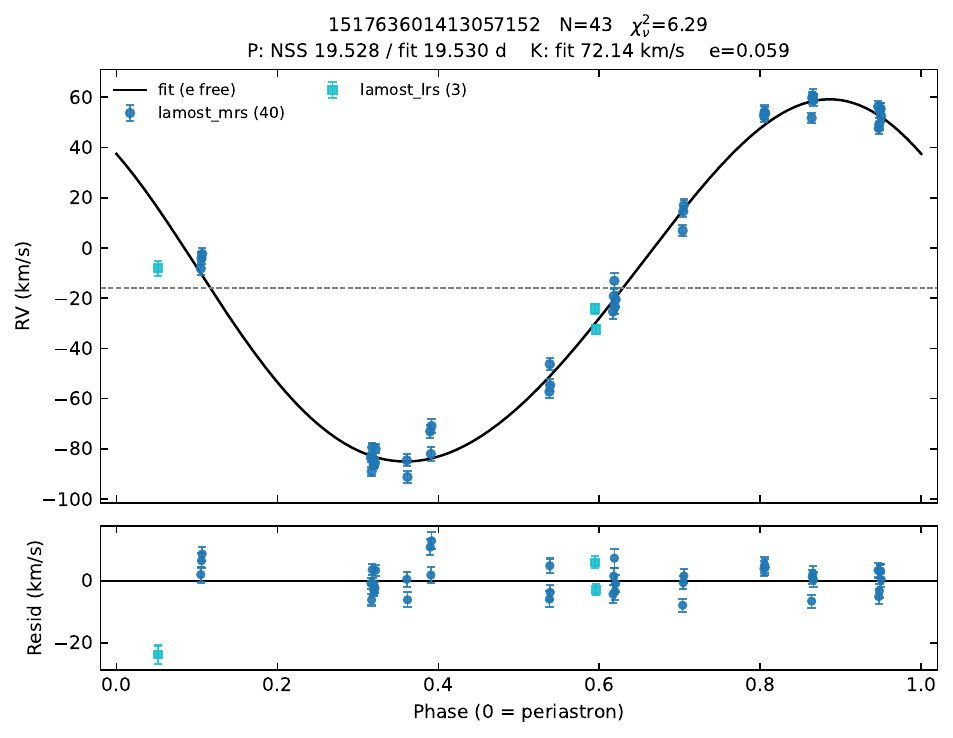}
    \includegraphics[width=0.45\textwidth]{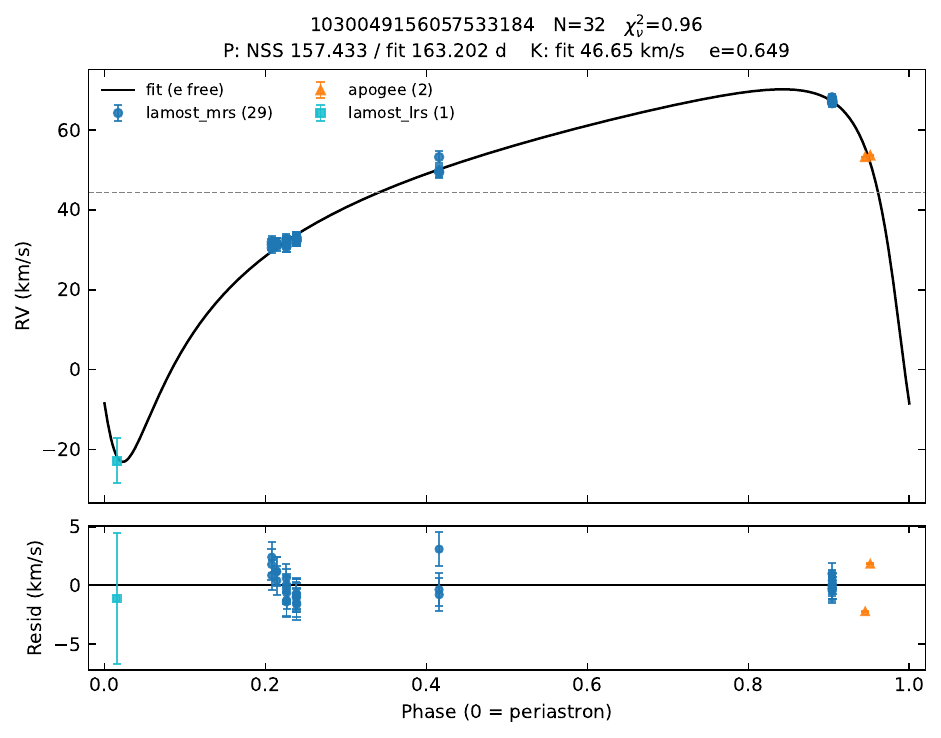}
    \includegraphics[width=0.45\textwidth]{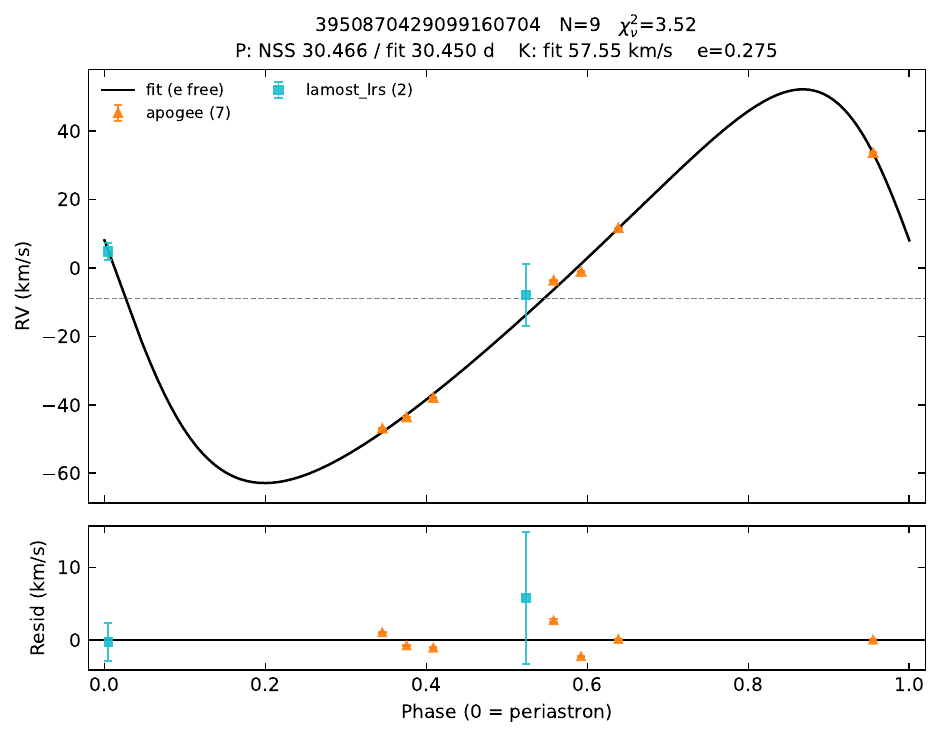}
    \includegraphics[width=0.45\textwidth]{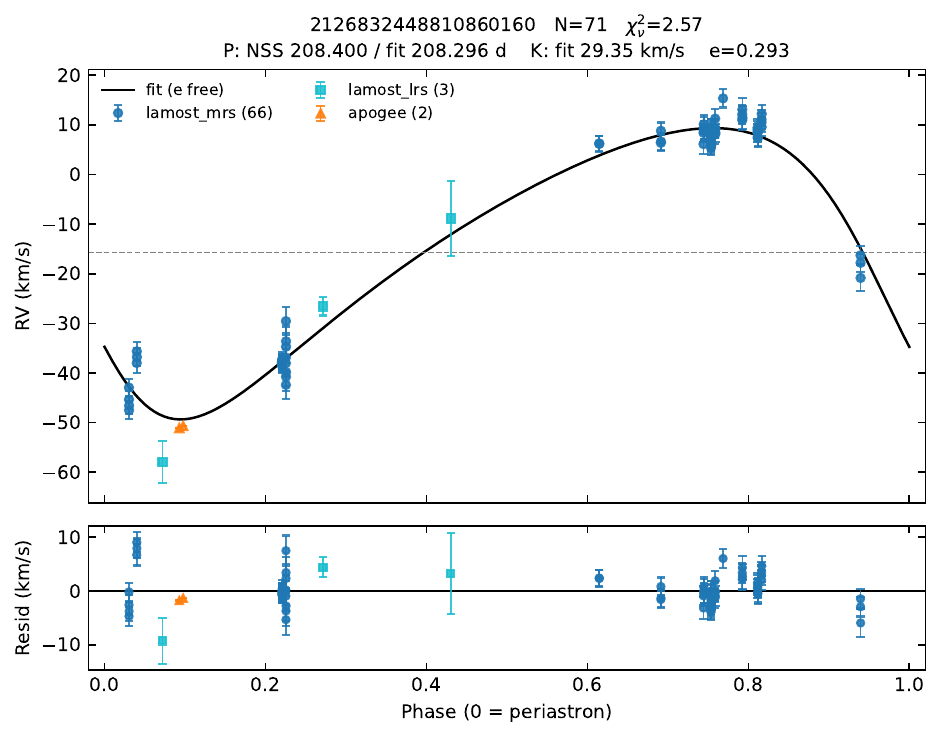}
    \caption{RV fitting of seven systems containing a companion with a minimum mass greater than $1.8\,M_{\odot}$.} 
    \label{rvfitting_for_10system.fig}
\end{figure}

\begin{figure}
    \center
    \includegraphics[width=0.45\textwidth]{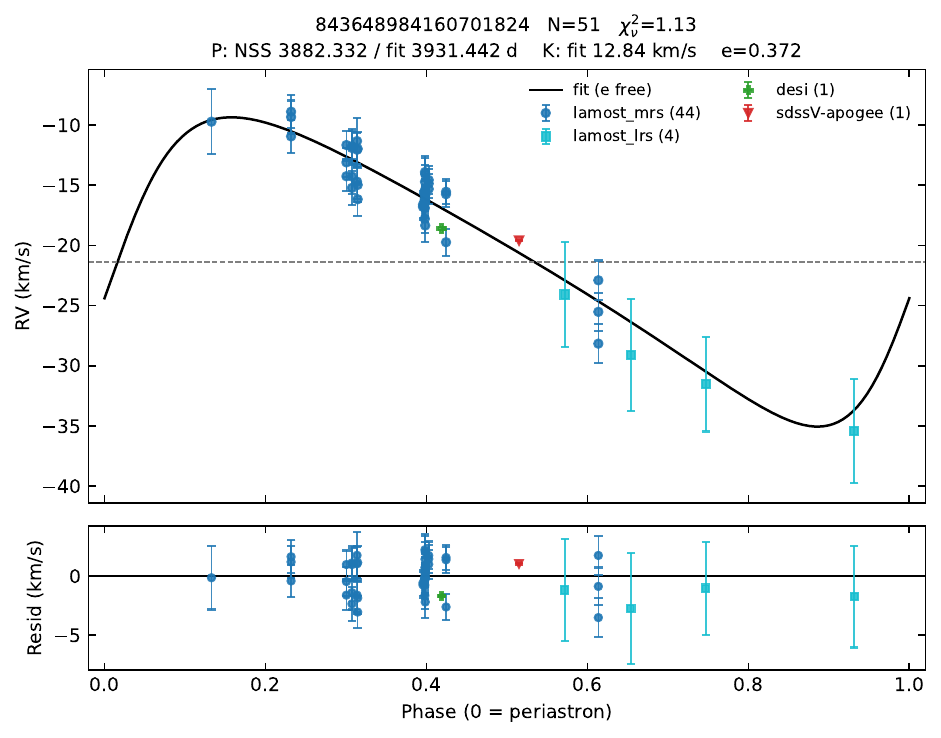}
    \caption{Continued. RV fitting of seven systems containing a companion with a minimum mass greater than $1.8\,M_{\odot}$.} 
\end{figure}

\end{document}